\documentclass[a4paper,11pt]{article}
\pdfoutput=1             
\usepackage{jheppub} 
\usepackage[export]{adjustbox}
\usepackage[utf8]{inputenc}
\usepackage{multirow}
\usepackage{bbold}
\usepackage[table]{xcolor}
\usepackage{slashed}
\usepackage{bm}
\usepackage{subfig}
\usepackage{float}
\usepackage{fancyvrb}
\usepackage{fvextra}
\usepackage{soul}
\usepackage{comment}
\usepackage[title]{appendix}
\usepackage{amsmath, amssymb}
\usepackage[dvipsnames]{xcolor}
\usepackage[compat=1.1.0]{tikz-feynman}
\usetikzlibrary{shapes,shadows,arrows}
\usepackage[space]{grffile}
\usepackage{bbold}
\usepackage{multirow}
\usepackage{tabularx}
\newcommand{\SO}{\text{SO}}
\newcommand{\SU}{\text{SU}}
\newcommand{\U}{\text{U}}

\makeatletter
\gdef\@fpheader{}
\makeatother

\title{Baryogenesis in SO(10) asymptotic unification models}
\author[a,b]{Aldo~Deandrea,}
\affiliation[a]{Universit\'e Lyon 1, CNRS, IP2I, UMR 5822, Villeurbanne, France}
\affiliation[b]{Department of Physics, University of Johannesburg,
PO Box 524, Auckland Park 2006, South Africa}
\affiliation[c]{Physik-Institut, Universität Zürich, CH-8057 Zürich, Switzerland}
\emailAdd{deandrea@ip2i.in2p3.fr}
\author[a,c]{Wanda~Isnard,}
\emailAdd{wanda.isnard@ens-lyon.fr}
\author[a]{Mohammed~Omer~Khojali,}
\emailAdd{m.khojali@ip2i.in2p3.fr}
\author[a]{Tom~Sampieri}
\emailAdd{t.sampieri@ip2i.in2p3.fr}

\abstract{We consider a $\SO(10)$ asymptotic unification model with one compactified extra-dimension on the orbifold $\mathcal{S}_1 / \mathbb{Z}_2 \times \mathbb{Z}_2'$. The gauge symmetry breaking in the extra dimension is implemented through appropriate parity assignments on the boundaries, giving a breaking pattern from $\SO(10)$ to the Pati-Salam group structure. As in other orbifold grand-unification constructions, the localization of chiral
zero modes and the orbifold parities suppress dangerous proton decay operators while still allowing baryon number violating effects in the early Universe. We consider the scenario where baryogenesis occurs at the Pati-Salam breaking scale, showing that consistent baryon asymmetry values are produced when the compactification radius $R$ of the extra dimension is in the $10^{-14} - 10^{-16}$ GeV$^{-1}$ range, consistent both with proton decay limits and typical unification scale values.}

\begin{document}
\maketitle

\section{Introduction}

\paragraph{}
The origin of the baryon asymmetry of the Universe (BAU) remains one of the most profound open questions at the interface of particle physics and cosmology. Cosmological measurements of the Cosmic Microwave Background (CMB) and Big Bang Nucleosynthesis (BBN) highly constrain this excess of matter over antimatter, which is commonly quantified by the baryon-to-photon ratio~\cite{Riotto:1998bt, Bodeker:2020ghk, ParticleDataGroup:2020ssz, Hooper:2020otu, Davidson:2008bu, Davidson:2002qv, Buchmuller:2005eh, Datta:2025vyu}:
\begin{equation}
    \eta_B \equiv \frac{n_B - n_{\bar{B}}}{n_\gamma} \sim \left(6.1 \pm0.3\right) \times 10^{-10} \,.
\end{equation}
Within the Standard Model (SM), dynamically generating this asymmetry is impossible: the electroweak phase transition is not strongly first-order, and the $\text{CP}$-violating phases in the CKM matrix are too small. 

According to Sakharov's conditions, any successful mechanism of baryogenesis requires baryon number ($\text{B}$) violation, $\text{C}$ and $\text{CP}$ violation, and a departure from thermal equilibrium~\cite{Sakharov:1967dj, Sakharov:1991, Pereira:2023xiw}. Grand Unified Theories (GUTs) provide a naturally compelling framework to realise these conditions through the out of equilibrium decays of heavy gauge or Higgs bosons \cite{Kolb_1996,Gu_2008,Hooper_2021}. However, traditional four-dimensional ($4\text{D}$) GUTs are severely constrained by phenomenological bounds, most notably rapid proton decay mediated by the very same gauge bosons that generate the asymmetry. 

Extra-dimensional orbifold GUTs offer an elegant resolution to these competing demands~\cite{Langacker:1980js, Buchmuller:2004eg, Nath:2006ut, Cacciapaglia:2023ghp, Abdalgabar:2017cjw, Cacciapaglia:2023kyz}. By compactifying the extra dimensions on an orbifold, the localisation of chiral zero mode fermions at different fixed points, combined with the projection of specific gauge states under orbifold parities, naturally suppresses dangerous dimension-6 proton decay operators. Crucially, baryon number violating interactions can still proceed in the early Universe via the exchange of heavy Kaluza-Klein (KK) excitations rather than light degrees of freedom~\cite{Cacciapaglia:2020qky, Cacciapaglia:2022nwt, Cacciapaglia:2025bxs}. 

In this work, we investigate baryogenesis in a five-dimensional ($5\text{D}$) $\text{SO}(10)$ asymptotic unification model (aGUT) compactified on the orbifold $\mathcal{S}^{1}/(\mathbb{Z}_{2}\times\mathbb{Z}_{2}^{\prime})$~\cite{Bajc:2016efj, Khojali:2022gcq, Cacciapaglia:2024duu, Fang:2025hlc}. The orbifold parities break the bulk gauge symmetry down to the Pati-Salam (PS) \cite{Pati:1974yy} subgroup:
\begin{equation}
    \mathcal{G}_{\text{PS}} = \text{SU}(4)_{C}\times \text{SU}(2)_{L}\times \text{SU}(2)_{R} \,.
\end{equation}
The gauge bosons mediating baryon number violation belong to the $(\mathbf{6}, \mathbf{2}, \mathbf{2})$ representation of $\mathcal{G}_{\text{PS}}$. Lacking massless zero modes, they appear exclusively as a heavy KK tower. 

The mechanism we propose is driven by the out of equilibrium decays of these KK gauge states on the boundary branes, which generate a net $\text{B}$ asymmetry. The complex phases responsible for $\text{CP}$ violation originate entirely from brane-localized Yukawa and gauge couplings, leaving the bulk action structurally $\text{CP}$-conserving (see \cite{Haba:2002vc} for a similar construction in other 5D models). 

We compute the $\text{CP}$ asymmetry arising from the interference between tree level and one loop self energy and vertex correction diagrams. We write and solve the coupled Boltzmann equations governing the KK-mode decays, accounting for both the generation of the asymmetry and the relevant washout processes, and identify the parameter space that simultaneously yields the observed baryon-to-photon ratio $\eta_B$ while safely avoiding proton decay limits.

The paper is organised as follows. In section~\ref{sec:model}, we outline the setup of $5\text{D}$ $\text{SO}(10)$ and the details of the orbifold projection on $\mathcal{S}^{1}/(\mathbb{Z}_{2}\times\mathbb{Z}_{2}^{\prime})$. We present the one-loop effective potential on the $\mathcal{S}^{1}/(\mathbb{Z}_{2}\times\mathbb{Z}_{2}^{\prime})$ orbifold in section~\ref{sec:Potential}. Section~\ref{sec:cp-asym} is dedicated to calculating the $\text{CP}$ asymmetry from $\text{KK}$-mode decays, including the tree-level and one-loop contributions as well as the $\text{CP}$-violating phases. In section~\ref{sec:boltzmann}, we formulate and solve the Boltzmann equations for $\text{KK}$ gauge boson decays, evaluate the washout terms, and discuss the numerical results and parameter space for successful baryogenesis. We explore viable dark matter candidates specifically asymmetric dark matter from $H_{16}$ and axion dark matter within this framework in section~\ref{sec:DM}, and we summarize our conclusions and outlook in section~\ref{sec:discussion}.

\section{Structure of the model}
\label{sec:model}

\paragraph{}
We consider a minimal $5\text{D}$ spacetime where the extra dimension $y$ is compactified on an $\mathcal{S}^1/(\mathbb{Z}_2 \times \mathbb{Z}_2')$ orbifold of radius $R$, following the setup of \cite{Fang:2025hlc, Khojali:2022gcq}. The resulting physical interval is bounded by two boundary branes located at the fixed points $y_0 = 0$ and $y_1 = \pi R / 2$. The bulk $\text{SO}(10)$ gauge symmetry is broken by assigning parities $(P_1, P_2)$ to the fields under the orbifold reflections. Acting on the $\mathbf{10}$-dimensional vector representation of $\text{SO}(10)$, we choose the parity matrices to be
\begin{equation}
\begin{aligned}
P_1 &= \text{diag}(+1,\dots,+1) \otimes 
\begin{pmatrix} 
1 & 0 \\ 
0 & 1 
\end{pmatrix}, \\
P_2 &= \text{diag}(\underbrace{+1,\dots,+1}_{p=3},\underbrace{-1,\dots,-1}_{q=2}) \otimes 
\begin{pmatrix} 
1 & 0 \\ 
0 & 1 
\end{pmatrix}.
\end{aligned}
\end{equation}
These parity assignments break the bulk $\text{SO}(10)$ gauge symmetry down to the PS subgroup $\text{SU}(4)_C \times \text{SU}(2)_L \times \text{SU}(2)_R$. In this framework, $\text{SU}(4)_C$ unifies quarks and leptons within a single multiplet, while $\text{SU}(2)_L$ and $\text{SU}(2)_R$ correspond to the left- and right-handed weak interactions, respectively. The model does not include a gauge scalar, which corresponds to the gauge bosons $A_5$ zero-modes. Yukawa interactions can nevertheless be generated by introducing a scalar field transforming in the $\mathbf{10}$ representation of $\text{SO}(10)$. Fermions of a single generation are embedded in the spinorial and antispinorial representation, ${\bf 16}$ and ${\bf \overline{16}}$, which decompose under the PS subgroup as
\begin{equation}
\begin{split}
    \Psi_{\mathbf{16}}^{(+,+)} & \;\rightarrow\; (\mathbf{4}, \mathbf{2}, \mathbf{1})^{(+,+)} \oplus (\mathbf{\overline{4}}, \mathbf{1}, \mathbf{2})^{(+,-)}\,, \\
    \Psi_{\mathbf{\overline{16}}}^{(+,-)} & \;\rightarrow\; (\mathbf{4}, \mathbf{2}, \mathbf{1})^{(+,-)} \oplus (\mathbf{\overline{4}}, \mathbf{1}, \mathbf{2})^{(+,+)}\,,
\end{split}
\end{equation}
where $(\mathbf{4}, \mathbf{2}, \mathbf{1})$ contains the left-handed quarks and leptons, and $(\mathbf{\overline{4}}, \mathbf{1}, \mathbf{2})$ contains their right-handed counterparts. The superscripts in the left-hand side of the equation correspond to the intrinsic parities of the fermionic fields, which we will omit for clarity in the following. The explicit field content decomposed under the PS subgroup is summarized in table~\ref{tab:fields_so10}.

\begin{table}[tbp]
\centering
\small
\renewcommand{\arraystretch}{1.2}
\setlength{\tabcolsep}{10pt}
\begin{tabular}{ |l|c|c| } 
\hline
\textbf{Field} & \textbf{$\text{SO}(10)$ Rep.} & \textbf{PS zero modes} \\
\hline
$\Psi_{\mathbf{16}}$ & $\mathbf{16}$ & $\psi_L = (q_L,\, l_L) \in (\mathbf{4},\mathbf{2},\mathbf{1})$,  \\
$\Psi_{\mathbf{\overline{16}}}$ & $\mathbf{\overline{16}}$ & $\psi_R = (q_R,\, l_R) \in (\mathbf{4},\mathbf{1},\mathbf{2})$ \\
$H_{\bf 10}$ & $\mathbf{10}$ & $H = (\mathbf{1},\mathbf{2},\mathbf{2})$ \\
$H_{\bf 16}$ & ${\bf 16}$ & $h_{16}=({\bf \overline{4},1,2}) $ \\
\hline 
\end{tabular}
\caption{Field content and representations in the $5\text{D}$ $\text{SO}(10)$ model with their corresponding Pati-Salam decompositions.}
\label{tab:fields_so10}
\end{table}

The adjoint representation of $\text{SO}(10)$, namely the $\mathbf{45}$, containing the gauge bosons, decomposes under the PS subgroup as
\begin{equation}
\mathbf{45} \;\rightarrow\;
(\mathbf{15},\mathbf{1},\mathbf{1})^{(+,+)} \oplus
(\mathbf{1},\mathbf{3},\mathbf{1})^{(+,+)} \oplus
(\mathbf{1},\mathbf{1},\mathbf{3})^{(+,+)} \oplus
(\mathbf{6},\mathbf{2},\mathbf{2})^{(+,-)}\,,
\end{equation}
where the superscripts $(P_1,P_2)$ denote the parity assignments under the orbifold projections. The gauge bosons relevant for baryon number violation reside in the $(\mathbf{6},\mathbf{2},\mathbf{2})$ component,
\begin{equation}
X_\mu \;\in\; (\mathbf{6},\mathbf{2},\mathbf{2})\,.
\end{equation}
These states transform as colour triplets under $\text{SU}(3)_C \subset \text{SU}(4)_C$ and mediate interactions between quarks and leptons. In particular, they induce baryon-number-violating processes of the type $qq \to q\ell$, which are characteristic of grand unified theories.

The exact profile of the wave functions depends on the geometry of the extra dimension, i.e., whether it is warped or flat. In what follows, we restrict our discussion to the case of a flat extra dimension for simplicity, noting that the warped case can be obtained as a generalisation. The wave functions and the corresponding KK masses are uniquely determined by the boundary parities~\cite{Alezraa:2025lct}, as detailed in table~\ref{tab:kk_modes}.

\begin{table}[tbp]
\centering
\renewcommand{\arraystretch}{1.2}
\setlength{\tabcolsep}{12pt}
\begin{tabular}{|c|c|c|}
\hline
\textbf{Parities} $(P_1, P_2)$ & \textbf{Wave Function} $f_n(y)$ & \textbf{KK Mass} $m_n$ \\
\hline
$(+, +)$ & $\mathcal{N} \cos\left(\frac{2ny}{R}\right)$ & $\frac{2n}{R}$ \\[1ex]
$(-, -)$ & $\mathcal{N} \sin\left(\frac{2(n+1)y}{R}\right)$ & $\frac{2(n+1)}{R}$ \\[1ex]
$(+, -)$ & $\mathcal{N} \cos\left(\frac{(2n+1)y}{R}\right)$ & $\frac{2n+1}{R}$ \\[1ex]
$(-, +)$ & $\mathcal{N} \sin\left(\frac{(2n+1)y}{R}\right)$ & $\frac{2n+1}{R}$ \\
\hline 
\end{tabular}
\caption{Parity assignments, wave functions, and KK masses on the $\mathcal{S}^1/(\mathbb{Z}_2 \times \mathbb{Z}_2')$ orbifold. We have $n \in \mathbb{N}_0$, and $\mathcal{N} = \sqrt{2/(\pi R)}$ is the normalisation factor.}
\label{tab:kk_modes}
\end{table}

 In particular, we deduce from table \ref{tab:kk_modes} that only the $(+, +)$ states possess a massless zero mode ($n=0$), allowing for a natural origin of the chiral $4\text{D}$ fields. The minimal gauge-invariant action in $5\text{D}$ for the gauge and fermionic sector is given by
\begin{equation}
S_{\text{bulk}} = \int \text{d}^4x \int_0^L \text{d}y \, 
\bigg[ i\overline{\Psi}(x,y)\Gamma^M D_M \Psi(x,y) - \frac{1}{4}F^{A}_{MN}F^{A\,MN} \bigg] ,
\end{equation}
where $D_M = \partial_M - i g_5 A_M^a T^a$ is the covariant derivative and $g_5$ is the $5\text{D}$ gauge coupling. The bulk contribution yields the interaction term
\begin{equation}
\mathcal{L}_{5\text{D}} \supset g_5 \, \overline{\Psi}_{\bf 16} \gamma^\mu A_\mu \Psi_{\bf 16} + \text{h.c.}
\end{equation}
After dimensional reduction, the $4\text{D}$ coupling to the fermion zero modes takes the form
\begin{equation}
\mathcal{L}_{4\text{D}} \supset \sum_n g_5 
\underbrace{\int_0^L \text{d}y \, f_A^{(n)}(y) f_{16}^{(0)}(y) f_{16}^{(0)}(y)}_{I_n} 
\, \overline{\psi}_{16}(x) \gamma^\mu \psi_{16}(x) \, A_\mu^{(n)}(x) + \text{h.c.},
\end{equation}
where the bulk overlap integral is defined as
\begin{equation}
I_n \equiv \int_0^L \text{d}y \, f_A^{(n)}(y) f_{16}^{(0)}(y) f_{16}^{(0)}(y)\,.
\end{equation}
If the zero-mode left- and right-handed fermions are localized far apart, $I_n$ is exponentially suppressed. In \cite{Fang:2025hlc}, tree-level baryon-number violation for the zero modes is forbidden by localizing the two chiralities in distinct bulk spinors. To enable baryon-number-violating decays of heavy gauge or KK bosons into SM fermions, one can introduce brane-localized mixing terms coupling the separated chiral zero modes to each other, or coupling the zero modes to KK fermions of opposite chirality.

In many orbifold GUT constructions, the left- and right-handed zero-mode SM fermions reside in different bulk spinors, and the odd-parity GUT gauge bosons, such as the heavy $X_\mu$-type states, have vanishing bulk overlap with these zero modes. Brane-localized operators at the orbifold fixed points can couple these heavy KK gauge bosons to the SM zero modes, allowing for baryon number violating decays in the early universe. To allow couplings of the odd $X_\mu$ gauge KK modes (with parity $(+,-)$) to zero-mode fermions, we introduce brane-localized operators at $y = y_0=0$ of the form
\begin{equation}\label{eq:brane_lagrangian}
\mathcal{L}_{\text{brane}} = \delta(y - y_0) \, \lambda_{ij} \, 
\overline{\psi}^{i}_{16}(x) \, \gamma^{\mu} A_{\mu}^{(n)}(x) \, \psi^{j}_{16}(x) + \text{h.c.}    
\end{equation}
Upon KK reduction, the $4\text{D}$ coupling originating from this brane contribution is given by
\begin{equation}
G_n^{\text{brane}} = \lambda  f_A^{(n)}(y_0) f_{\psi}^{(0)}(y_0) f_{\psi}^{(0)}(y_0).
\end{equation}
The total effective $4\text{D}$ coupling of the $n$-th KK mode is obtained by summing the bulk overlap integral and the brane-localized contribution:
\begin{equation}
G_n = g_5 I_n + \lambda f_A^{(n)}(y_0) f_{\psi}^{(0)}(y_0) f_{\psi}^{(0)}(y_0),
\label{Gn}
\end{equation}
where the bulk overlap term $g_5 I_n$ is often negligible for zero-mode fermions and odd gauge KK bosons. This coupling is responsible for $ B$-violating interactions necessary for baryogenesis. In order to satisfy the Sakharov conditions~\cite{Sakharov:1967dj, Hooper:2020otu}, a viable model must also violate $\text{C}$ and $\text{CP}$ symmetry, which can be realized in such KK decays by considering a complex coupling matrix $\lambda$, which is therefore assumed to be present in the model. We do not investigate here the many possible higher-energy mechanisms allowing for this, but we can simply mention that geometrical mechanisms via higher dimensional completions, such as compactifications of complex moduli in string theory can be an appealing possibility (see for example \cite{Erler:1991nr,Dent:2001cc,Kobayashi:2003gf,Ishiguro:2024xph}). In our effective description, the physical $\text{CP}$-violating phase arises in the effective $4\text{D}$ theory after KK reduction, although the $5\text{D}$ gauge interactions in the bulk are real and $\text{CP}$-conserving. 

In our setup, the orbifold parities ensure that the $(\mathbf{6}, \mathbf{2}, \mathbf{2})$ components do not possess zero modes, thereby eliminating tree-level baryon number violating couplings among the light SM fermions. Furthermore, the chiral zero modes of the bulk fermions are localized at different fixed points, preventing direct couplings of zero-mode gauge bosons to both chiralities simultaneously. Consequently, dangerous dimension-six operators responsible for proton decay are not generated at tree level. With the KK gauge boson masses chosen near or above the GUT scale, and assuming small brane-localized couplings, proton decay is highly suppressed, in safe agreement with experimental bounds.

\section{One-Loop Effective Potential on \(\mathcal{S}_1 / \mathbb{Z}_2 \times \mathbb{Z}_2'\) Orbifold}\label{sec:Potential}
\paragraph{}
In this section, we will detail the spontaneous breaking of the PS gauge group down to the SM through the use of a scalar in the spinorial representation $H_{\bf 16}$. Its decomposition under $\SU(4)_C \times \SU(2)_L \times \SU(2)_R$ is given by:
\begin{equation}
    {\bf 16}^{(+,-)} \to ({\bf \bar{4},1,2})^{(+,+)} + ({\bf 4,2,1})^{(+,-)}\,. 
\end{equation}
In terms of the SM gauge group, the components are:
\begin{equation}
\begin{split}
    ({\bf \bar{4},1,2}) & \to ({\bf \bar{3},1})_{1/3} + ({\bf \bar{3},1})_{-2/3} + ({\bf 1,1})_1 + ({\bf 1,1})_0 \,,\\
    ({\bf 4,1,2}) & \to ({\bf 3,2})_{1/6} + ({\bf 1,2})_{-1/2}\,.
\end{split}
\end{equation}
In order to break the PS gauge group down to the SM, the scalar field $H_{\mathbf{16}}$ must acquire a VEV along its SM-singlet component:
\begin{equation}
    \langle H_{\bf 16} \rangle = \frac{v_{16}}{\sqrt{2}} | ({\bf 1,1)_0} \rangle \,. 
    \label{H16VEV}
\end{equation} 
The minimal tree-level scalar potential for $H_{\mathbf{16}}$ consistent with $\text{SO}(10)$ symmetry takes the form:
\begin{equation}
    V_{\rm tree}(H_{\bf 16}) = - \mu_{16}^2 H_{\bf 16}^{\dagger} H_{\bf 16} + \lambda_{16} \left( H_{\bf 16}^{\dagger} H_{\bf 16}  \right)^2\,, 
\end{equation}
such that $v_{16} = \sqrt{\mu_{16}^2 / \lambda_{16}}$. The general form of the Coleman-Weinberg (CW) effective potential is given by:
\begin{equation}
    V_{\rm CW}= \frac{1}{2} \sum_I (-1)^{F_I} n_I \sum_{n=-\infty}^{+\infty} \int \frac{{\rm d}^4 p}{(2\pi)^4} \log \left(p^2+m_I^2 +m_n^2  \right)\,,
\end{equation}
with $m_n=(2n+\alpha)/R$, where $\alpha=0$ for $(++)$ and $(--)$ modes and $\alpha=1$ for $(+-)$ and $(-+)$ modes. Performing the Poisson resummation, we obtain, as in \cite{Cacciapaglia:2005da}:
\begin{equation}
    V_{\rm CW}= \frac{3}{64 \pi^2} \frac{1}{(\pi R)^4} \sum_I (-1)^{1+F_I} n_I \sum_n \frac{e^{-\kappa_I n} \cos(2\pi \alpha n)}{n^3} \left(\frac{\kappa_I^2}{3}+ \frac{\kappa_I}{n} + \frac{1}{n^2}  \right)\,,
\end{equation}
with $\kappa_I = 2\pi m_I R$. We can then define functions $F^{\pm}_{\kappa}$ as follows:
\begin{equation}
    F_{\kappa}^{\pm} = \frac{3}{2} \sum_{n=1}^{\infty} \frac{(-1)^{\xi n} e^{-\kappa n}}{n^3} \left( \frac{\kappa^2}{3} + \frac{\kappa}{n} + \frac{1}{n^2} \right),
\end{equation}
with $\xi=0$ for $F_{\kappa}^{+}$ and $\xi=1$ for $F_{\kappa}^{-}$. The function $F_{\kappa}^{+}$ corresponds to the $(++)$ and $(--)$ modes, while $F_{\kappa}^{-}$ corresponds to the $(+-)$ and $(-+)$ modes. The next step is to determine the spectrum $m_I$ resulting from the breaking of PS to the SM. To determine the gauge boson mass spectrum resulting from this spontaneous symmetry breaking, we expand the scalar kinetic term around the VEV:
\begin{equation}
    (D_M H_{\bf 16})^{\dagger} (D^M H_{\bf 16}) \supset g^2 \langle H_{\bf 16} \rangle^{\dagger} T^A T^B \langle H_{\bf 16} \rangle A_M^A A^{MB}\,. 
 \end{equation}
The VEV in \eqref{H16VEV} breaks $\SU(4)_C$ down to $\SU(3)_C \times \U(1)_{B-L}$, giving rise to six broken generators associated with the massive vector leptoquarks (see Table~\ref{Table:16mass}) $X_4 = (\mathbf{3}, \mathbf{1})_{-1/3}$ and $\bar{X}_4 = (\bar{\mathbf{3}}, \mathbf{1})_{1/3}$. Concurrently, it breaks $\SU(2)_R$, causing the right-handed charged gauge bosons $W_R^\pm$ to acquire mass. In analogy with the SM, $W_{R}^3$ and $B_{B-L}$ mix through the bilinear mass term:
 \begin{equation}
     (D_M H_{\bf 16})^{\dagger} (D^M H_{\bf 16}) \supset \frac{v_{16}^2}{8} \left( g_R W_R^3-g_{B-L} B_{B-L} \right)^2\,. 
 \end{equation}
In close analogy with the SM electroweak symmetry breaking, diagonalizing the gauge boson mass matrix yields
 \begin{equation}
     m_{Z_R}^2=\frac{1}{4} (g_R^2+g_{B-L}^2) v_{16}^2~~~~~~\text{and}~~~~~~m_{B_Y}^2=0\,,
 \end{equation}
where $B_Y$ denotes the gauge field associated with the orthogonal, unbroken SM hypercharge generator, defined by
\begin{equation}
    Y = T_{R}^3 + \frac{B-L}{2} \, .
\end{equation}

\begin{table}[h]
\centering
\begin{tabular}{|c |c| c|}
\hline
{\bf Field} & {\bf Multiplicity} & {\bf Mass squared $m^2$} \\
\hline
$X_4/Y_4$ & $3/3$ & $\frac{g_4^2 v_{16}^2}{4}$ \\
$W_R^{\pm}$ & $2$ & $\frac{g_R^2 v_{16}^2}{4}$ \\
$Z_R$ & $1$ & $\frac{1}{4} \left( g_R^2+g_{B-L}^2 \right) v_{16}^2$ \\
\hline
\end{tabular}
\caption{Gauge mass spectrum from the VEV of $H_{\bf 16}$.}\label{Table:16mass}
\end{table}
Furthermore, there are no Yukawa-type fermionic contributions from $H_{\bf 16}$ alone, as $\text{SO}(10)$ gauge invariance forbids a bilinear coupling to the fermion multiplets. Regarding the scalar spectrum, $9$ Goldstone bosons are absorbed by the heavy gauge bosons ($W_R^\pm, Z_R$, and $X_4$), leaving the radial mode as a CP-even neutral scalar state with mass
\begin{equation}
    m^2_{({\bf 1,1})_0}=2 \lambda_{16} v_{16}^2.
\end{equation}
As $H_{16}$ zero modes have $16$ real components, it remains $6$ massless Goldstones, leading to a constant contribution to the effective potential. Without considering this constant, the total effective CW potential is given by:
\begin{equation}
    V_{\rm CW}(v_{16})= \frac{-1}{32 \pi^2} \frac{1}{(\pi R)^4}\left( 3 V_{\rm gauge}(v_{16}) + 2V_{\rm scalar}(v_{16}) \right)\,,
\end{equation}
where 
\begin{equation}
\begin{split}
    V_{\rm gauge}(v_{16}) & = 6 F^+_{\kappa_{XY}}+2 F^+_{\kappa_{W_R}}+F^+_{\kappa_{Z_R}}\,, \\
    V_{\rm scalar}(v_{16}) & =  F^+_{\kappa_{({\bf 1,1})_0}}\,.
\end{split}
\end{equation}

The effective potential derived above can also be used to investigate the thermal history of the PS symmetry breaking transition. For this purpose, it must be extended by including the thermal contributions, together with the appropriate resummation of the daisy diagrams. In the case of a first order phase transition, the corresponding departure from equilibrium is potentially relevant for baryogenesis, although in this work the $B$ asymmetry is generated through out of equilibrium decay of massive KK gauge bosons $X^{\mu}$ into fermions. The phase transition may nevertheless affect this mechanism through contributions to the KK gauge bosons masses and decay rates. However, if the nucleation temperature of the PS-SM phase transition is much lower than $m_{X^{(0)}}$, the KK gauge bosons abundance is exponentially suppressed at the time of the transition. In particular, if the decays have already generated the final $B$ asymmetry and the washout processes have frozen at the time of the transition, its direct effect on the baryogenesis mechanism can be neglected. We can then suppose that the PS breaking scale $v_{16}$ is much lower than the KK scale, allowing us to neglect the effect of this phase transition on the baryogenesis mechanism.

\section{CP asymmetry}\label{sec:cp-asym}
\paragraph{}
CP violation does not arise at tree level in the gauge sector of the model; it appears only through the quantum interference between the tree level amplitude and loop-induced electroweak contributions~\cite{Cline:2006ts, Shaposhnikov:2009zzb}. Consequently, the lowest-order non-trivial contribution to a physical CP-violating asymmetry necessitates the calculation of the imaginary parts arising from loop diagrams. To evaluate this effect quantitatively, we consider in the following the decay of the $n$-th KK excitation of the gauge boson, $X_\mu^{(n)}$, into a pair of SM fermion zero modes:
\begin{equation}
X_\mu^{(n)} \to f \bar f ,
\end{equation}

\subsection{Tree-level decay}
\paragraph{}
The partial decay width of the $n$-th KK gauge boson is
\begin{equation}
\Gamma_n
=
\frac{1}{8\pi}
\left| \mathcal{M}^{(n)}_{\rm tree} \right|^2
m_{X^{(n)}}
\sqrt{1-\frac{4m_f^2}{m_{X^{(n)}}^2}}\,,
\label{eq:Gamma_tree}
\end{equation}
where $m_f$ denotes the final state fermion mass. Since the fermions relevant for baryogenesis are effectively massless compared to the KK scale, we will set $m_f \simeq 0$ throughout this section.
The tree-level amplitude can be written as
\begin{equation}
\mathcal{M}^{(n)}_{\rm tree}
=
G_n\,
\bar v(p_1)\gamma^\mu u(p_2)\,
\varepsilon^{(n)}_\mu(k),
\label{eq:M_tree}
\end{equation}
where $G_n$ is the effective coupling that contains both the bulk overlap contribution and the localised term of the brane. The matrix element squared in the massless limit for the fermions reads
\begin{equation}
\left|\mathcal{M}^{(n)}_{\rm tree}\right|^2
= \frac{1}{3}|G_n|^2 m_{X^{(n)}}^2.
\label{eq:Mtree_sq}
\end{equation}

\subsection{One-loop contribution}
\paragraph{}
The CP asymmetry originates from the interference of the tree amplitude with one-loop vertex corrections. The relevant interaction terms involve KK fermions, KK scalars, and KK gauge bosons,
\begin{equation}
\mathcal{L}_{\rm int}
\supset
G_n\,\bar\Psi^{(m)}\gamma^\mu T_A \Psi^{(m)} A_\mu^{(n)}
+
\kappa_{ijk}\,\phi_i^{(m)}\psi_j^{(m)}\psi_k^{(0)}
+\text{h.c.}
\label{eq:L_int}
\end{equation}
which generate the loop diagrams shown in Table~\ref{tab:triangle_vertices}-\ref{tab:triangle_diagram}. The one loop amplitude for the decay of $X_\mu^{(n)}$ into zero-mode fermions can be parameterized as
\begin{equation}
\mathcal{M}^{(n)}_{\rm loop}
=
\frac{1}{16\pi^2}\,
G_n\left(18\,y_{10}^2-12\,G_n^2\right)
\bar v(p_1)\gamma^\mu u(p_2)\,
\varepsilon^{(n)}_\mu(k).
\label{eq:M_loop}
\end{equation}
Here $y_{10}$ denotes the Yukawa coupling associated with the scalar in the $\mathbf{10}$ representation, while $G_n$ is again the effective gauge coupling of the KK mode to the fermions.

\subsection{CP phases}

\paragraph{}
The CP asymmetry arises from interference between the tree-level amplitude and one-loop corrections with both complex coupling phases and an absorptive contribution. This contribution is obtained by cutting internal lines that can simultaneously go on-shell, requiring that the intermediate states satisfy the appropriate kinematic threshold conditions. The CP asymmetry associated with the decay of the $n$-th KK mode is defined as \cite{Barrow:1991}
\begin{equation}
\varepsilon_n
=
\frac{
\Gamma(X_\mu^{(n)}\to f f)
-
\Gamma(X_\mu^{(n)}\to \bar f\,\bar f)
}{
\Gamma(X_\mu^{(n)}\to f f)
+
\Gamma(X_\mu^{(n)}\to \bar f\,\bar f)
}.
\end{equation}
At leading order in the loop expansion, it takes the form
\begin{equation}
\varepsilon_n
\simeq
\frac{
2\,\text{Im}\!\left[
\mathcal{M}^{(n)}_{\rm tree}\,
\mathcal{M}^{(n)\dagger}_{\rm loop}
\right]
}{
\left|\mathcal{M}^{(n)}_{\rm tree}\right|^2
}.
\label{eq:epsilon_def}
\end{equation}
Substituting eqs.~\eqref{eq:M_tree} and \eqref{eq:M_loop} into eq.~\eqref{eq:epsilon_def}, we find the CP asymmetry:
\begin{equation}
\varepsilon_n
=
-\frac{1}{8\pi^2}
\,\text{Im}\!\left(18\,y_{10}^2-12\,G_n^2\right).
\label{eq:epsilon_final}
\end{equation}

The non-vanishing imaginary part in eq.~\eqref{eq:epsilon_final} originates from complex phases in either the Yukawa coupling $y_{10}$ or the effective KK coupling $G_n$, providing the source of CP violation required for baryogenesis. In section~\ref{sec:boltzmann}, this asymmetry is incorporated into the system of Boltzmann equations governing the out of equilibrium KK decays and the evolution of the net baryon asymmetry.

\begin{table}[t]
\centering
\small
\renewcommand{\arraystretch}{1.1}
\setlength{\tabcolsep}{6pt}
\begin{tabular}{|p{3cm}| p{3cm}| p{2.7cm}| p{5.1cm}|}
\hline
\textbf{External particle} & \textbf{Internal loop} & \textbf{Representation} & \textbf{Vertex type and coupling} \\
\hline
Heavy KK gauge boson \(X_\mu^{(n)}\) &
KK fermion \(\Psi_{16}^{(m)}\) + KK scalar \(H_{10}^{(m)}\) &
Gauge boson \(\mathbf{45}\), fermion \(\mathbf{16}\), scalar \(\mathbf{10}\) &
Gauge: \(G_n X_\mu \bar{\Psi}_{16} \gamma^\mu \Psi_{16}\) \newline Yukawa: \(y_{10} \overline{\Psi}_{\bf 16} H_{10} \Psi_{\bf 16}\) 
\\
\hline
Heavy KK gauge boson \(X_\mu^{(n)}\) &
KK gauge boson \(X_\mu^{(m)}\) + KK fermion \(\Psi^{(p)}\) &
Gauge bosons \(\mathbf{45}\), fermions \(\mathbf{16}\) &
Triple gauge: \(G_n f^{abc} X_\mu^{a} X_\nu^{b} X_\rho^{c}\) \newline Gauge-fermion: \(G_n X_\mu \bar{\Psi}_{\bf 16} \gamma^\mu \Psi_{\bf 16}\) 
\\
\hline
\end{tabular}
\caption{Field content and vertices for one-loop triangle diagrams contributing to heavy KK gauge boson interactions.}
\label{tab:triangle_vertices}
\end{table}

\begin{table}[h!]
\begin{tabular}{ |p{4cm}|p{5cm}|p{4.5cm}| }
 \hline
{\bf Feynman diagram }   & {\bf Matrix element $i\mathcal{M}$} & {\bf $\SO(10)$ generator factor }\\
 \hline
 ~ \newline \vspace{0.5cm}
\begin{minipage}{0.2\textwidth} \begin{center}
\begin{tikzpicture}[baseline={([yshift=-0.8ex]current bounding box.center)}]
  \begin{feynman}
    \vertex (a1){\(\psi_{16}\)};
    \vertex[right=.5cm of a1] (c1);
    \vertex[below=.5cm of c1] (d1);
    \vertex[right=0.1cm of d1] (e1);
    \vertex[right=1cm of a1] (b1);
    \vertex[below=1cm of b1] (a2);
    \vertex[below=0.05cm of a2] (e3);
    \vertex[right=1cm of a2] (a3){\(X_\mu\)};  
    \vertex[below=2cm of a1] (a4){\(\overline{\psi_{16}}\)};
    \vertex[below=1.5cm of a1] (c2);
    \vertex[right=.5cm of c2] (d2);
    \vertex[right=0.1cm of d2] (e2);
    \diagram* {
      {[edges=fermion]
        (a1) -- (a2) -- (a4)
      },
      (a2) -- [boson] (a3),
      (d1) -- [scalar] (d2),
    };
  \end{feynman}
\end{tikzpicture}
\end{center} \end{minipage}
& ~ \newline ~ \newline \begin{equation*}
   \approx i \frac{1}{16\pi^2} \frac{1}{\epsilon} \bar{v}(p_1)\gamma^\mu u(p_2)\varepsilon_\mu
\end{equation*}
& ~ \newline ~ \newline
\begin{equation*}
    Y^{cb}_k \Sigma^{dc}_A Y^{ad}_k = 18\, y_{10}^2 G_n  \; .
\end{equation*}\\
 \hline
 ~ \newline \vspace{0.5cm}
\begin{minipage}{0.2\textwidth} \begin{center}
\begin{tikzpicture}[baseline={([yshift=-0.8ex]current bounding box.center)}]
  \begin{feynman}
    \vertex (a1){\(\psi_{16}\)};
    \vertex[right=.5cm of a1] (c1);
    \vertex[below=.5cm of c1] (d1);
    \vertex[right=0.1cm of d1] (e1);
    \vertex[right=1cm of a1] (b1);
    \vertex[below=1cm of b1] (a2);
    \vertex[below=0.05cm of a2] (e3);
    \vertex[right=1cm of a2] (a3){\(X_\mu\)};
    \vertex[below=2cm of a1] (a4){\(\overline{\psi_{16}}\)};
    \vertex[below=1.5cm of a1] (c2);
    \vertex[right=.5cm of c2] (d2);
    \vertex[right=0.1cm of d2] (e2);

    \diagram* {
      {[edges=fermion]
        (a1) -- (a2) -- (a4)
      },
      (a2) -- [boson] (a3),
      (d1) -- [photon] (d2),
    };
  \end{feynman}
\end{tikzpicture}
\end{center} \end{minipage}
& ~ \newline ~ \newline \begin{equation*}
     \approx -i \frac{1}{16\pi^2} \frac{4}{\epsilon} \bar{v}(p_1) \gamma^\mu u(p_2)\varepsilon_\mu
\end{equation*}
& ~ \newline ~ \newline
\begin{equation*}
\Sigma^{cb}_A\Sigma^{dc}_A\Sigma^{ad}_A = 3\, G_{n}^3 \; .
\end{equation*}\\
    \hline
  \end{tabular}
  \caption{Triangle diagrams, matrix elements, and $\SO(10)$ generator contractions for $\SO(10)$ aGUT one loop amplitudes. The latter follow the conventions and basis exposed in \cite{so10}.}\label{tab:triangle_diagram}
\end{table}

\section{Boltzmann Equations for KK Gauge Boson Decays}\label{sec:boltzmann}
\paragraph{}
The dynamical evolution of the comoving yields of the KK gauge bosons, $Y_{X^{(n)}}$, and the generated baryon asymmetry, $Y_B$, across the KK tower is governed by a system of coupled Boltzmann equations. Introducing the reference evolution variable $z \equiv m_{X^{(0)}}/T$ together with the mode dependent variables $z_n \equiv m_{X^{(n)}}/T$, the yield of each KK mode evolves as
\begin{equation}
\frac{d Y_{X^{(n)}}}{dz} = - D_n(z) \left( Y_{X^{(n)}}(z_n) - Y_{X^{(n)}}^{\text{eq}}(z_n) \right) , \label{eq:boltz_X}
\end{equation}
and the net baryon asymmetry yield obeys
\begin{equation}
\frac{d Y_B}{dz} = -\sum_{n=0}^{N_{\text{KK}}-1} \varepsilon_n D_n(z) \left( Y_{X^{(n)}}(z_n) - Y_{X^{(n)}}^{\text{eq}}(z_n) \right) + W(z)\, Y_B(z) \,, \label{eq:boltz_asym}
\end{equation}
where $\varepsilon_n$ denotes the CP asymmetry generated in the decay of the $n$-th KK mode, and the dimensionless decay factor is defined by
\begin{equation}
D_n(z) = \frac{\Gamma_n}{H(T)\, z}\,.
\label{eq:decay_factor}
\end{equation}
In the radiation-dominated era, the Hubble expansion rate is given by
\begin{equation}
H(T) = \frac{1.66\,\sqrt{g_*}\, T^2}{M_{\text{Pl}}}\,,
\label{eq:hubble_rate}
\end{equation}
where $T = m_{X^{(0)}}/z$ is the photon temperature, $g_*$ is the effective number of relativistic degrees of freedom, and $M_{\text{Pl}}$ is the Planck mass.

The washout term $W(z)$ parametrizes processes that deplete the generated baryon asymmetry~\cite{Eisele:2007ws}. Summing over all $N_{\text{KK}}$ states in the tower, it takes the form
\begin{equation}
W(z) = \sum_{n=0}^{N_{\text{KK}}-1} D_n(z) = \sum_{n=0}^{N_{\text{KK}}-1} \frac{\Gamma_n}{H(T)\, z}\,,
\label{eq:washout_rate}
\end{equation}
with a smooth regularization applied in the numerical integration at very small arguments to ensure stability across the full range of $z$.
The equilibrium comoving yield of each massive KK mode is given by
\begin{equation}
Y_{X^{(n)}}^{\text{eq}}(z_n) = \frac{45 g_{X}}{4\pi^4 g_*} \, z_n^2 K_2(z_n) \,,
\label{eq:eq_abundance}
\end{equation}
with $g_{X} = 3$ represents the physical degrees of freedom of the massive vector boson, and $K_2(x)$ denoting the modified Bessel function of the second kind. The partial decay width $\Gamma_n$ of the $n$-th KK state is determined by its effective coupling $G_n$ to the matter fields:
\begin{equation}
\Gamma_n = \frac{|G_n|^2\, m_{X^{(n)}}}{24\pi}\,.
\label{eq:Gn_width}
\end{equation}
To gauge the washout efficiency relative to Hubble expansion at the lightest KK scale, we introduce the decay parameter
\begin{equation}
K_0 \equiv \left. \frac{\Gamma_0}{H} \right|_{T = m_{X^{(0)}}} = \frac{\Gamma_0}{1.66\,\sqrt{g_*}\, m_{X^{(0)}}^2 / M_{\text{Pl}}}\,.
\label{eq:K0_parameter}
\end{equation}
In the weak washout regime ($K_0 \ll 1$), inverse decays are out of equilibrium when the KK gauge bosons freeze out, leaving the final asymmetry determined primarily by direct decays. Conversely, in the strong washout regime ($K_0 \gg 1$), washout processes are highly active, requiring a full numerical solution of the Boltzmann network.

Once baryon-number-violating interactions freeze out and entropy conservation holds for the comoving yield $Y_B$, the present day baryon-to-photon ratio is related to the asymptotic yield at $z_{\max}$ via the ratio of the present entropy density to the present photon number density~\cite{Buchmuller:2005eh, Datta:2025vyu}
\begin{equation}
\eta_B = \frac{s_0}{n_{\gamma,0}}\, Y_B(z_{\max}) \simeq 7.04\, Y_B(z_{\max})\,.
\label{eq:eta_B_final}
\end{equation}

\begin{figure}[h!]
\centering \includegraphics[width=0.65\textwidth]{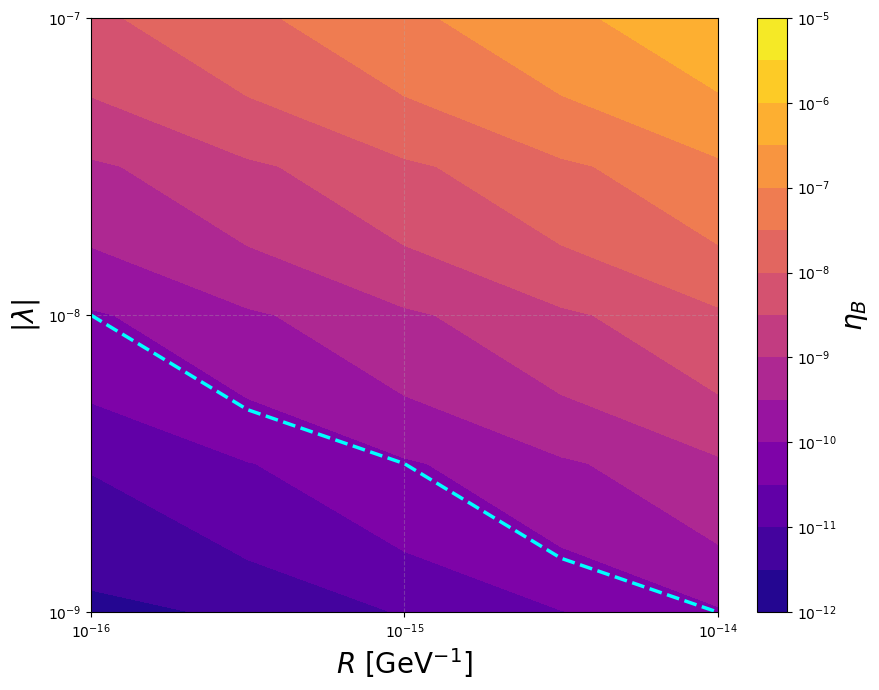}
\caption{Allowed parameter space in the plane of relevant model parameters under the combined constraints from current experimental limits on the proton decay lifetime and the requirement of reproducing the observed baryon asymmetry of the universe (BAU). The dashed cyan contour corresponds to the observed baryon-to-photon ratio $\eta_B$.}\label{Fig:PS} 
\end{figure}

\paragraph{}
In Figure~\ref{Fig:PS}, we show the viable parameter space in the $(R, |\lambda|)$ plane subject to the combined constraints from current experimental lower bounds on the proton lifetime and the requirement of generating the observed baryon asymmetry of the universe (BAU). The horizontal and vertical axes correspond to the compactification radius $R \in [10^{-16}, 10^{-14}]\,\text{GeV}^{-1}$ and the coupling $|\lambda| \in [10^{-9}, 10^{-7}]$, respectively, while the color shading indicates the resulting baryon-to-photon ratio $\eta_B$. The dashed cyan contour traces the observed value $\eta_B \simeq (6.1 \pm 0.3) \times 10^{-10}$, with the shaded region above it indicating the allowed parameter space consistent with proton decay limits. Successful baryogenesis is achieved across $R \sim 10^{-16}-10^{-14}\,\text{GeV}^{-1}$, corresponding to KK mass scale $M_{\text{KK}} \sim 1/R \sim 10^{14}-10^{16}\,\text{GeV}$, which naturally coincides with the grand unification scale.

\begin{figure}
\centering \includegraphics[width=0.49\textwidth]{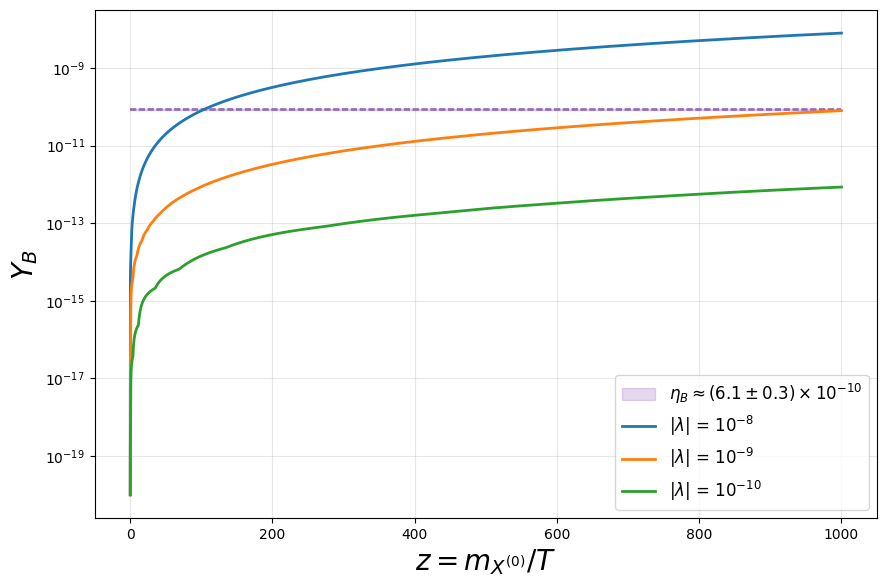}
\centering \includegraphics[width=0.49\textwidth]{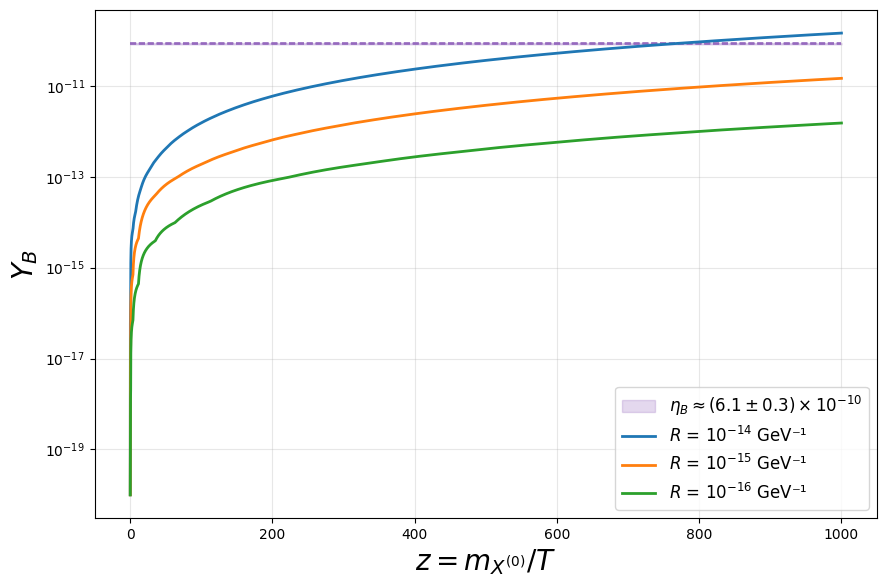}
\caption{Evolution of the comoving baryon asymmetry yield $Y_B$ as a function of $z = m_{X^{(0)}}/T$ for $N_{\text{KK}} = 200$ modes. \textbf{Left:} scan over the brane-localized coupling $|\lambda| = 10^{-8}$ (blue), $10^{-9}$ (orange), and $10^{-10}$ (green) at fixed compactification radius $R = 10^{-14}\,\text{GeV}^{-1}$. \textbf{Right:}  scan over the compactification radius $R = 10^{-14}\,\text{GeV}^{-1}$ (blue), $10^{-15}\,\text{GeV}^{-1}$ (orange), and $10^{-16}\,\text{GeV}^{-1}$ (green) at fixed brane-localized coupling $|\lambda| = 10^{-9}$. In both panels, the shaded purple band indicates the observed baryon-to-photon ratio $\eta_B \simeq (6.1 \pm 0.3) \times 10^{-10}$.}\label{Fig:YB} 
\end{figure}

In addition, the effective couplings \(G_n\) can be made sufficiently small by localizing the zero modes and choosing small brane couplings, so that the lightest relevant KK gauge bosons must lie at or above the scale set by \(R^{-1}\) in the range quoted above in order to remain consistent with current proton lifetime bounds. Figure~\ref{Fig:YB} illustrates the dynamical evolution of the comoving baryon asymmetry yield \(Y_B(z)\) with \(z = m_{X^{(0)}}/T\) across representative values of the brane coupling \(|\lambda|\) (left) and compactification radius \(R\) (right), highlighting how the generated asymmetry approaches and reaches the observed baryon-to-photon ratio \(\eta_B \simeq (6.1 \pm 0.3) \times 10^{-10}\).

\section{Dark matter candidates}\label{sec:DM}
\paragraph{}
Given that successful KK driven baryogenesis requires a compactification scale of $R^{-1} \sim 10^{14} - 10^{16}\,\text{GeV}$, the lightest KK mode of the bulk gauge bosons is far too massive to serve as conventional thermal cold dark matter. Nevertheless, our $\SO(10)/\text{PS}$ framework accommodates other promising dark matter (DM) candidates, namely asymmetric dark matter (ADM) and QCD axions.
\subsection{Asymmetric dark matter from $H_{\bf 16}$}
\paragraph{}The Higgs field $H_{\bf 16}$, introduced to help break the PS symmetry down to the SM~\cite{Fang:2025hlc}, resides in the spinorial $\mathbf{16}$ representation. It contains a SM singlet component, which can serve as a viable ADM candidate. In this construction, the stability of this singlet is guaranteed by KK parity. This is in contrast to conventional non-supersymmetric $\SO(10)$ ADM constructions~\cite{Nagata:2016knk}, where the stability of the dark matter candidate relies on a residual $\mathbb Z_2$ symmetry that survives only if the intermediate gauge symmetry is broken by a $\mathbf{126}$-plet Higgs. In our orbifold setup, the $B-L$ breaking can be achieved through the VEV of the $H_{\bf 16}$, thus eliminating the need for a $\mathbf{126}$-plet. Consequently, the stabilising symmetry emerges naturally from the geometry of the extra dimension rather than from a specific scalar sector, providing a clean and economical origin for DM stability.
\paragraph{}
The transfer of the baryon asymmetry to the dark sector proceeds via inelastic scattering processes mediated by the same heavy KK gauge bosons responsible for baryogenesis, namely the $(+,-)$ parity $X_{\mu}^{(n)}$ states with masses $m_{X^{(n)}} = (2n+1)/R$. These mediators couple the SM fields to the $H_{\bf 16}$ singlet through brane-localized operators analogous to eq.~\eqref{eq:brane_lagrangian}, with effective couplings controlled by the parameter $\lambda$. The efficiency of the asymmetry transfer, quantified by the ratio $\eta_{\text{DM}} / \eta_{B}$, depends on the overlap of the corresponding wave functions and on the magnitude of $\lambda$. A suppressed transfer efficiency, $\eta_{\text{DM}} < \eta_{B}$, can naturally arise if the relevant brane couplings are slightly smaller than those required for the baryogenesis sector.

In ADM scenarios, the observed ratio of DM to baryonic energy densities is determined by the mass of the DM particle and the relative asymmetries~\cite{ParticleDataGroup:2022pth}:
\[
\frac{\Omega_{\text{DM}}}{\Omega_B}\sim \frac{m_{\text{DM}}\cdot\eta_{\text{DM}}}{m_B\cdot\eta_B}\approx 5,
\]
where $m_B \simeq 0.94~\text{GeV}$ is the nucleon mass. For a DM mass $m_{\text{DM}} \sim 5~\text{GeV}$ and comparable asymmetries ($\eta_{\text{DM}}\sim \eta_B$), this relation naturally reproduces the observed ratio. This scale is a typical prediction of ADM models that seek to connect the DM relic abundance to the baryon asymmetry.

It is important to compare this mass range with current experimental constraints. Direct detection experiments such as LZ, PandaX-4T, and XENONnT place stringent upper bounds on the spin-independent scattering cross-section for light DM ($m_{\text{DM}} \lesssim 10~\text{GeV}$). In our framework, however, the mediators are the heavy KK gauge bosons with masses of the order $10^{14}$ - $10^{16}~\text{GeV}$. Consequently, the scattering cross sections are naturally suppressed by the high mediator mass scale. Additionally, if the singlet has a small mixing with the SM Higgs (suppressed by the GUT scale), its effective interactions with nucleons remain far below the experimental sensitivity. For lighter candidates, with $m_{\text{DM}} < 5~\text{GeV}$, the observed $\Omega_{\text{DM}}/\Omega_B$ ratio can still be achieved through a suppressed transfer efficiency $\eta_{\text{DM}} < \eta_B$, or if the DM candidate belongs to an alternative representation of the SM gauge group that modifies its effective number density relative to baryons. These possibilities are discussed in detail in Refs.~\cite{March-Russell:2011ang,Nagata:2016knk,Hooper:2004dc,Kitano:2004sv,Agashe:2004bm,Cosme:2005sb}.  
\subsection{Axion dark matter}
\paragraph{}
The second viable possibility is provided by the axion. A global Peccei-Quinn (PQ) symmetry~\cite{Peccei:1977hh} can be naturally embedded within the PS breaking chain, providing an elegant solution to the strong CP problem while simultaneously offering a cold DM candidate.

In this setup, a global $\U(1)_{\text{PQ}}$ symmetry can emerge naturally as an accidental global symmetry of the 5D action and the scalar potential. Under $\U(1)_{\text{PQ}}$, the bulk fermionic representations $\Psi_{\bf 16}$ and the scalar multiplets (such as $H_{\bf 16}$ or an auxiliary SM-singlet complex scalar field $\sigma$) carry non-trivial PQ charges. Spontaneous breaking of $\U(1)_{\text{PQ}}$ occurs when the scalar acquires a vacuum expectation value, $\langle \sigma \rangle = f_a/\sqrt{2}$, where $f_a$ denotes the axion decay constant~\cite{Babu:2015bna}.

The high compactification scale required for successful KK-driven baryogenesis, $R^{-1} \sim 10^{14} - 10^{16}\text{ GeV}$ (as discussed in section \ref{sec:boltzmann}), provides a natural value for an intermediate to high scale decay constant in the range $f_a \sim 10^{11} - 10^{16}\text{ GeV}$ without destabilizing the orbifold vacuum or interfering with the PS gauge symmetry breaking.

At lower energy scales, non-perturbative QCD instanton effects explicitly break the global $\U(1)_{\text{PQ}}$ symmetry down to a discrete subgroup at the QCD phase transition, dynamically setting the effective CP-violating parameter $\theta \rightarrow 0$ and yielding a light axion mass~\cite{Babu:2015bna}:
\begin{equation}
m_a \approx \frac{m_\pi f_\pi}{f_a} \approx 6\,\mu\text{eV} \left( \frac{10^{12}\text{ GeV}}{f_a} \right).
\end{equation}
The cold axion abundance is generated predominantly through the vacuum misalignment mechanism. Assuming a misalignment angle $\phi_i$, the present-day relic density is given by~\cite{Babu:2015bna,Sikivie:2006ni}:
\begin{equation}
\Omega_a h^2 \approx 0.7 \left( \frac{f_a}{10^{12}\text{ GeV}} \right)^{7/6} \left(\frac{\phi_i}{\pi}\right)^2,
\end{equation}

\begin{figure}
\centering \includegraphics[width=0.49\textwidth]{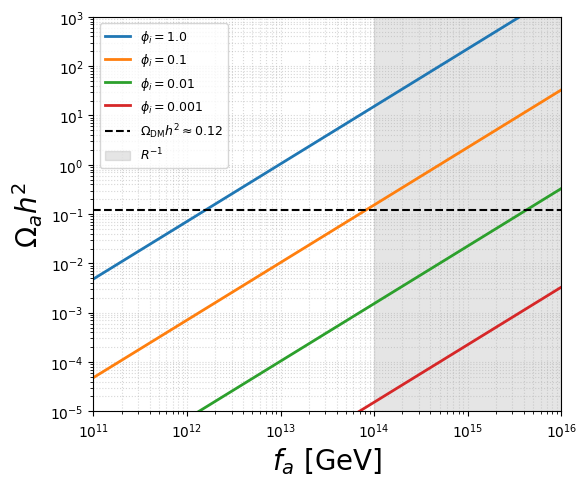}
\centering \includegraphics[width=0.49\textwidth]{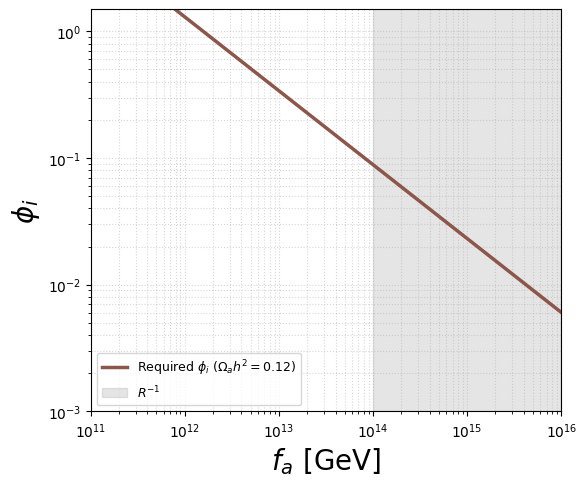}
\caption{\textbf{Left:} The axion relic abundance $\Omega_a h^2$ generated via the vacuum misalignment mechanism as a function of the axion decay constant $f_a$ for various initial misalignment angles $\phi_i \in [10^{-3}, 1.0]$. The dashed horizontal black line marks the measured DM relic density $\Omega_{\text{DM}} h^2 \approx 0.12$~\cite{Planck:2015fie,Planck:2013jfk}. \textbf{Right:} The required initial misalignment angle $\phi_i$ as a function of $f_a$ to saturate the total DM abundance ($\Omega_a h^2 = 0.12$). In both panels, the shaded gray region denotes the high compactification scale $R^{-1} \sim 10^{14}-10^{16}\text{ GeV}$ characteristic of the 5D $\SO(10)$ setup, demonstrating that high scale axions reproduce the observed DM density for mild misalignment angles ($\phi_i \sim 10^{-2} - 10^{-1}$).}\label{Fig:Axion} 
\end{figure}

For high decay scales, near the compactification scale ($f_a \sim 10^{14} - 10^{16}\text{ GeV}$), reproducing the observed DM density $\Omega_{\text{DM}} h^2 \approx 0.12$ requires a moderately small initial misalignment angle ($\phi_i \sim 10^{-2} - 10^{-1}$), a standard feature in high-scale GUT axion models (see Figure~\ref{Fig:Axion}). Thus, embedding $\U(1)_{\text{PQ}}$ within the $\SO(10)/\mathcal{G}_{\text{PS}}$ structure can yield a solution to the strong CP problem and accounts for the observed DM relic density as well as KK baryogenesis.

\begin{figure}[h!]
\centering\includegraphics[width=0.65\textwidth]{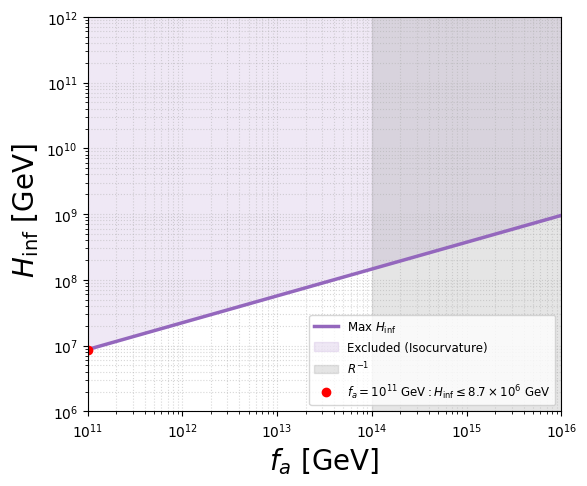}\caption{\label{fig:isocurvature_bound}Upper bound on the inflation scale $H_{\text{inf}}$ as a function of the axion decay constant $f_a$ imposed by CMB isocurvature constraints from Planck~\cite{Planck:2015fie,Planck:2013jfk}. The solid purple line represents the maximum allowed Hubble scale during inflation, with the purple shaded region is excluded due to excessive cold DM isocurvature perturbations. The red circle highlights the reference point $H_{\text{inf}} \le 8.7 \times 10^6 \text{~GeV}$ at $f_a = 10^{11} \text{~GeV}$. The grey shaded region indicates the compactification scale regime ($f_a \ge 10^{14} \text{~GeV}$).}
\end{figure}

In the regime of high decay constant relevant to GUT ($f_a \sim 10^{14} - 10^{16}\text{~GeV}$), the upper bound on the scale of inflation relaxes significantly compared to standard low scale models. When PQ symmetry is broken prior to inflation, axion quantum fluctuations induce cold DM isocurvature perturbations, which are strictly constrained by Planck CMB observations via~\cite{Babu:2015bna} 
\begin{equation}
H_{\text{inf}} \le 0.87 \times 10^7 \text{ GeV} \left( \frac{f_a}{10^{11} \text{ GeV}} \right)^{0.40}. 
\end{equation}
While $f_a = 10^{11}\text{~GeV}$ imposes a strict bound of $H_{\text{inf}} \le 8.7 \times 10^6\text{~GeV}$, probing the GUT window ($f_a \sim 10^{14} - 10^{16}\text{~GeV}$) increases the allowed inflationary scale to $H_{\text{inf}} \approx 1.5 \times 10^8\text{~GeV}$ and $1.0 \times 10^9\text{~GeV}$, respectively. Thus, despite requiring suppressed misalignment angles ($\phi_i \ll 1$) or entropy dilution to avoid over-closure, high scale $f_a$ scenarios provide greater flexibility for accommodating higher scale inflation models without violating CMB isocurvature limits (see Figure~\ref{fig:isocurvature_bound}).

\section{Conclusions and outlook}\label{sec:discussion}

\paragraph{}
We have investigated baryogenesis in a 5D $\SO(10)$ aGUT model compactified on the $\mathcal{S}^1/(\mathbb{Z}_2 \times \mathbb{Z}_2^\prime)$ orbifold with gauge symmetry breaking down to the PS group. Unlike standard thermal leptogenesis scenarios in which a primordial $B-L$ asymmetry is reprocessed by sphalerons, the heavy KK gauge bosons $X_\mu^{(n)}$ in the $({\bf 6,2,2})$ representation generate a net baryon number directly through out-of-equilibrium decays. At the SM level, brane-localized interactions at $y_0 = 0$ induce $\Delta B \neq 0$ transitions controlled by small brane couplings $\lambda$, while spontaneous breaking of PS and $\U(1)_{B-L}$ via the scalar $H_{\bf{16}}$ can introduce $B-L$ violating interactions prior to electroweak sphaleron freeze-out.

Numerically solving the coupled KK Boltzmann equations across the compactification radius range $R \sim 10^{-16}-10^{-14}\,\text{GeV}^{-1}$, we find that the asymptotic yield $Y_B(z_{\max})$ reproduces the observed baryon-to-photon ratio $\eta_B \simeq (6.1 \pm 0.3) \times 10^{-10}$ via $\eta_B \simeq 7.04\,Y_B(z_{\max})$ across both weak- and strong-washout regimes as illustrated in Figure~\ref{Fig:PS} and Figure~\ref{Fig:YB}.

The construction satisfies the Sakharov conditions through baryon-number-violating processes mediated by the heavy $X_\mu^{(n)}$ KK gauge bosons in the $({\bf 6, 2, 2})$ PS representation, CP violation arising from complex phases in the brane-localized couplings (such as $\lambda$) and/or Yukawa couplings ($y_{10}$) in loop-level interference, and departure from thermal equilibrium driven primarily by the out-of-equilibrium decays of KK gauge states (with a potential contribution from a first-order phase transition associated with the $H_{\bf{16}}$ potential, though its direct effect on baryogenesis can be neglected when the PS breaking scale $v_{16}$ is well below the KK scale). Because the mechanism operates in the early Universe with the compactification scale in the range $R^{-1} \sim 10^{14} - 10^{16}\text{ GeV}$, the thermal and out-of-equilibrium dynamics of the KK tower are governed by the temperature relative to the KK masses $m_{X^{(n)}}$ and compactification scale $R^{-1}$, while remaining compatible with proton decay limits and inflationary/CMB constraints. 

Proton decay constraints are naturally satisfied because dangerous dimension-six $qqql$ operators are absent at tree level due to the orbifold parities, the spatial separation of chiral zero modes, and small brane couplings. Finally, we examined DM within the $\SO(10)/\text{PS}$ $\text{aGUT}$ setup, showing that it can accommodate asymmetric DM from $H_{\bf 16}$ stabilised by KK parity as well as high-scale $\text{QCD}$ axion DM consistent with the observed relic density and $\text{CMB}$ isocurvature limits on $H_{\text{inf}}$. 

\section*{Acknowledgements}
The work of M.O.K is supported by SAFE (Supporting At-Risk Researchers with Fellowships in Europe project), which is funded by the European Union (EU) under the Grant Agreement ref. 101148426. We would like to thank Giacomo Cacciapaglia, Roman Pasechnik and Anca Preda for comments on the manuscript.

\bibliographystyle{apsrev4-2}
\bibliography{biblio}

@inproceedings{Khojali:2022gcq,
    author = "Khojali, Mohammed Omer and Cornell, Alan S. and Deandrea, Aldo and Cacciapaglia, Giacomo and Abdalgabar, Ammar and Cot, Corentin",
    title = "{Asymptotic Grand Unification: The SO(10) case}",
    booktitle = "{1st Pan-African Astro-Particle and Collider Physics Workshop}",
    eprint = "2210.03596",
    archivePrefix = "arXiv",
    primaryClass = "hep-ph",
    month = "10",
    year = "2022"
}

@article{Fang:2025hlc,
    author = "Fang, Gao-Xiang and Wang, Zhi-Wei and Zhou, Ye-Ling",
    title = "{Asymptotic grand unification in SO(10) with one extra dimension}",
    eprint = "2505.08068",
    archivePrefix = "arXiv",
    primaryClass = "hep-ph",
    doi = "10.1007/JHEP08(2025)042",
    journal = "JHEP",
    volume = "08",
    pages = "042",
    year = "2025"
}

@article{Hooper:2020otu,
    author = "Hooper, Dan and Krnjaic, Gordan",
    title = "{GUT Baryogenesis With Primordial Black Holes}",
    eprint = "2010.01134",
    archivePrefix = "arXiv",
    primaryClass = "hep-ph",
    reportNumber = "FERMILAB-PUB-21-144-AE",
    doi = "10.1103/PhysRevD.103.043504",
    journal = "Phys. Rev. D",
    volume = "103",
    number = "4",
    pages = "043504",
    year = "2021"
}

@article{Davidson:2008bu,
    author = "Davidson, Sacha and Nardi, Enrico and Nir, Yosef",
    title = "{Leptogenesis}",
    eprint = "0802.2962",
    archivePrefix = "arXiv",
    primaryClass = "hep-ph",
    doi = "10.1016/j.physrep.2008.06.002",
    journal = "Phys. Rept.",
    volume = "466",
    pages = "105--177",
    year = "2008"
}

@article{Davidson:2002qv,
    author = "Davidson, Sacha and Ibarra, Alejandro",
    title = "{A Lower bound on the right-handed neutrino mass from leptogenesis}",
    eprint = "hep-ph/0202239",
    archivePrefix = "arXiv",
    reportNumber = "OUTP-02-10P, IPPP-02-16, DCPT-02-32",
    doi = "10.1016/S0370-2693(02)01735-5",
    journal = "Phys. Lett. B",
    volume = "535",
    pages = "25--32",
    year = "2002"
}

@inproceedings{Cline:2006ts,
    author = "Cline, James M.",
    title = "{Baryogenesis}",
    booktitle = "{Les Houches Summer School - Session 86: Particle Physics and Cosmology: The Fabric of Spacetime}",
    eprint = "hep-ph/0609145",
    archivePrefix = "arXiv",
    month = "9",
    year = "2006"
}

@article{Shaposhnikov:2009zzb,
    author = "Shaposhnikov, Mikhail",
    editor = "Bernabeu, J. and Botella, F. J. and Mavromatos, N. E. and Mitsou, V. A.",
    title = "{Baryogenesis}",
    doi = "10.1088/1742-6596/171/1/012005",
    journal = "J. Phys. Conf. Ser.",
    volume = "171",
    pages = "012005",
    year = "2009"
}

@article{Eisele:2007ws,
    author = "Eisele, Marc-Thomas",
    title = "{Leptogenesis with many neutrinos}",
    eprint = "0706.0200",
    archivePrefix = "arXiv",
    primaryClass = "hep-ph",
    reportNumber = "TUM-HEP-669-07",
    doi = "10.1103/PhysRevD.77.043510",
    journal = "Phys. Rev. D",
    volume = "77",
    pages = "043510",
    year = "2008"
}

@article{Cacciapaglia:2005da,
    author = "Cacciapaglia, Giacomo and Csaki, Csaba and Park, Seong Chan",
    title = "{Fully radiative electroweak symmetry breaking}",
    eprint = "hep-ph/0510366",
    archivePrefix = "arXiv",
    doi = "10.1088/1126-6708/2006/03/099",
    journal = "JHEP",
    volume = "03",
    pages = "099",
    year = "2006"
}

@article{Cacciapaglia:2023ghp,
    author = "Cacciapaglia, Giacomo and Deandrea, Aldo and Pasechnik, Roman and Wang, Zhi-Wei",
    title = "{Asymptotic ultraviolet-safe unification of gauge and Yukawa couplings: The exceptional case}",
    eprint = "2302.11671",
    archivePrefix = "arXiv",
    primaryClass = "hep-th",
    doi = "10.1016/j.physletb.2024.138629",
    journal = "Phys. Lett. B",
    volume = "852",
    pages = "138629",
    year = "2024"
}

@article{Abdalgabar:2017cjw,
    author = "Abdalgabar, Ammar and Khojali, Mohammed Omer and Cornell, Alan S. and Cacciapaglia, Giacomo and Deandrea, Aldo",
    title = "{Unification of gauge and Yukawa couplings}",
    eprint = "1706.02313",
    archivePrefix = "arXiv",
    primaryClass = "hep-ph",
    doi = "10.1016/j.physletb.2017.11.033",
    journal = "Phys. Lett. B",
    volume = "776",
    pages = "231--235",
    year = "2018"
}

@article{Cacciapaglia:2023kyz,
    author = "Cacciapaglia, Giacomo",
    title = "{Systematic classification of aGUT models in five dimensions: the SU(N) kinship}",
    eprint = "2309.10098",
    archivePrefix = "arXiv",
    primaryClass = "hep-ph",
    doi = "10.1007/JHEP12(2023)162",
    journal = "JHEP",
    volume = "12",
    pages = "162",
    year = "2023"
}

@article{Alezraa:2025lct,
    author = "Alezraa, Timothe and Cacciapaglia, Giacomo and Deandrea, Aldo",
    title = "{Leptogenesis in five-dimensional asymptotic grand unification models}",
    eprint = "2503.14397",
    archivePrefix = "arXiv",
    primaryClass = "hep-ph",
    doi = "10.1007/JHEP08(2025)162",
    journal = "JHEP",
    volume = "08",
    pages = "162",
    year = "2025"
}

@article{Sakharov:1967dj,
    author = "Sakharov, A. D.",
    title = "{Violation of CP Invariance, C asymmetry, and baryon asymmetry of the universe}",
    doi = "10.1070/PU1991v034n05ABEH002497",
    journal = "Pisma Zh. Eksp. Teor. Fiz.",
    volume = "5",
    pages = "32--35",
    year = "1967"
}

@article{ParticleDataGroup:2020ssz,
    author = "Zyla, P. A. and others",
    collaboration = "Particle Data Group",
    title = "{Review of Particle Physics}",
    doi = "10.1093/ptep/ptaa104",
    journal = "PTEP",
    volume = "2020",
    number = "8",
    pages = "083C01",
    year = "2020"
}

@article{Sakharov:1991,
	author = {A. D. Sakharov},
	title = {Violation of CP in variance, C asymmetry, and baryon asymmetry of the universe},
	publisher = {Physics-Uspekhi},
	year = {1991},
	journal = {Phys. Usp.},
	volume = {34},
	number = {5},
	pages = {392-393},
	url = {https://ufn.ru/en/articles/1991/5/h/},
	doi = {10.1070/PU1991v034n05ABEH002497}
}

@article{Buchmuller:2004eg,
    author = "Buchmuller, W. and Covi, L. and Emmanuel-Costa, D. and Wiesenfeldt, S.",
    title = "{Flavour structure and proton decay in 6D orbifold GUTs}",
    eprint = "hep-ph/0407070",
    archivePrefix = "arXiv",
    reportNumber = "CERN-PH-TH-2004-043, DESY-03-202",
    doi = "10.1088/1126-6708/2004/09/004",
    journal = "JHEP",
    volume = "09",
    pages = "004",
    year = "2004"
}

@article{Cacciapaglia:2020qky,
    author = "Cacciapaglia, Giacomo and Cornell, Alan S. and Cot, Corentin and Deandrea, Aldo",
    title = "{Minimal SU(5) asymptotic grand unification}",
    eprint = "2012.14732",
    archivePrefix = "arXiv",
    primaryClass = "hep-th",
    doi = "10.1103/PhysRevD.104.075012",
    journal = "Phys. Rev. D",
    volume = "104",
    number = "7",
    pages = "075012",
    year = "2021"
}

@article{Cacciapaglia:2022nwt,
    author = "Cacciapaglia, Giacomo and Abdalgabar, Ammar and Cot, Corentin and Cornell, Alan S. and Deandrea, Aldo and Khojali, Mohammed Omer",
    title = "{SU(5) aGUT: a minimal asymptotic grand unification model}",
    eprint = "2211.11430",
    archivePrefix = "arXiv",
    primaryClass = "hep-th",
    doi = "10.22323/1.414.0419",
    journal = "PoS",
    volume = "ICHEP2022",
    pages = "419",
    year = "2023"
}

@article{Nath:2006ut,
    author = "Nath, Pran and Fileviez Perez, Pavel",
    title = "{Proton stability in grand unified theories, in strings and in branes}",
    eprint = "hep-ph/0601023",
    archivePrefix = "arXiv",
    doi = "10.1016/j.physrep.2007.02.010",
    journal = "Phys. Rept.",
    volume = "441",
    pages = "191--317",
    year = "2007"
}

@article{Langacker:1980js,
    author = "Langacker, Paul",
    title = "{Grand Unified Theories and Proton Decay}",
    reportNumber = "SLAC-PUB-2544",
    doi = "10.1016/0370-1573(81)90059-4",
    journal = "Phys. Rept.",
    volume = "72",
    pages = "185",
    year = "1981"
}

@article{Bajc:2016efj,
    author = "Bajc, Borut and Sannino, Francesco",
    title = "{Asymptotically Safe Grand Unification}",
    eprint = "1610.09681",
    archivePrefix = "arXiv",
    primaryClass = "hep-th",
    reportNumber = "CP3-ORIGINS-2016-046",
    doi = "10.1007/JHEP12(2016)141",
    journal = "JHEP",
    volume = "12",
    pages = "141",
    year = "2016"
}

@article{Cacciapaglia:2024duu,
    author = "Cacciapaglia, Giacomo and Cornell, Alan S. and Deandrea, Aldo and Isnard, Wanda and Pasechnik, Roman and Preda, Anca and Wang, Zhi-Wei",
    title = "{General vacuum stability of orbifold gauge breaking and application to asymptotic grand unification}",
    eprint = "2409.16137",
    archivePrefix = "arXiv",
    primaryClass = "hep-ph",
    doi = "10.1103/PhysRevD.111.095013",
    journal = "Phys. Rev. D",
    volume = "111",
    number = "9",
    pages = "095013",
    year = "2025"
}

@inproceedings{Riotto:1998bt,
    author = "Riotto, Antonio",
    title = "{Theories of baryogenesis}",
    booktitle = "{ICTP Summer School in High-Energy Physics and Cosmology}",
    eprint = "hep-ph/9807454",
    archivePrefix = "arXiv",
    reportNumber = "CERN-TH-98-204",
    pages = "326--436",
    month = "7",
    year = "1998"
}

@article{Bodeker:2020ghk,
    author = "Bodeker, Dietrich and Buchmuller, Wilfried",
    title = "{Baryogenesis from the weak scale to the grand unification scale}",
    eprint = "2009.07294",
    archivePrefix = "arXiv",
    primaryClass = "hep-ph",
    reportNumber = "DESY 20-141, DESY-20-141",
    doi = "10.1103/RevModPhys.93.035004",
    journal = "Rev. Mod. Phys.",
    volume = "93",
    number = "3",
    pages = "035004",
    year = "2021"
}

@article{Cacciapaglia:2025bxs,
    author = "Cacciapaglia, Giacomo and Cornell, Alan S. and Deandrea, Aldo and Isnard, Wanda and Pasechnik, Roman and Preda, Anca and Wang, Zhi-Wei",
    title = "{Are there minimal exceptional aGUTs from stable 5D orbifolds?}",
    eprint = "2501.13118",
    archivePrefix = "arXiv",
    primaryClass = "hep-ph",
    doi = "10.1140/epjc/s10052-025-14215-9",
    journal = "Eur. Phys. J. C",
    volume = "85",
    number = "5",
    pages = "496",
    year = "2025"
}

@article{Nagata:2016knk,
    author = "Nagata, Natsumi and Olive, Keith A. and Zheng, Jiaming",
    title = "{Asymmetric Dark Matter Models in SO(10)}",
    eprint = "1611.04693",
    archivePrefix = "arXiv",
    primaryClass = "hep-ph",
    reportNumber = "UT--16--31, UMN--TH--3612-16, FTPI--MINN--16-32",
    doi = "10.1088/1475-7516/2017/02/016",
    journal = "JCAP",
    volume = "02",
    pages = "016",
    year = "2017"
}

@article{ParticleDataGroup:2022pth,
    author = "Workman, R. L. and others",
    collaboration = "Particle Data Group",
    title = "{Review of Particle Physics}",
    doi = "10.1093/ptep/ptac097",
    journal = "PTEP",
    volume = "2022",
    pages = "083C01",
    year = "2022"
}

@article{Haba:2002vc,
    author = "Haba, Naoyuki and Shimizu, Yasuhiro",
    title = "{Gauge Higgs unification in the five-dimensional E(6), E(7), and E(8) GUTs on orbifold}",
    eprint = "hep-ph/0212166",
    archivePrefix = "arXiv",
    reportNumber = "DPNU-02-39",
    doi = "10.1103/PhysRevD.69.059902",
    journal = "Phys. Rev. D",
    volume = "67",
    pages = "095001",
    year = "2003",
    note = "[Erratum: Phys.Rev.D 69, 059902 (2004)]"
}

@article{March-Russell:2011ang,
    author = "March-Russell, John and McCullough, Matthew",
    title = "{Asymmetric Dark Matter via Spontaneous Co-Genesis}",
    eprint = "1106.4319",
    archivePrefix = "arXiv",
    primaryClass = "hep-ph",
    reportNumber = "OUTP-11-42P",
    doi = "10.1088/1475-7516/2012/03/019",
    journal = "JCAP",
    volume = "03",
    pages = "019",
    year = "2012"
}

@article{Babu:2015bna,
    author = "Babu, K. S. and Khan, S.",
    title = "{Minimal nonsupersymmetric $SO(10)$ model: Gauge coupling unification, proton decay, and fermion masses}",
    eprint = "1507.06712",
    archivePrefix = "arXiv",
    primaryClass = "hep-ph",
    doi = "10.1103/PhysRevD.92.075018",
    journal = "Phys. Rev. D",
    volume = "92",
    number = "7",
    pages = "075018",
    year = "2015"
}

@article{Hooper:2004dc,
    author = "Hooper, Dan and March-Russell, John and West, Stephen M.",
    title = "{Asymmetric sneutrino dark matter and the Omega(b) / Omega(DM) puzzle}",
    eprint = "hep-ph/0410114",
    archivePrefix = "arXiv",
    reportNumber = "OUTP-04-17P",
    doi = "10.1016/j.physletb.2004.11.047",
    journal = "Phys. Lett. B",
    volume = "605",
    pages = "228--236",
    year = "2005"
}

@article{Kitano:2004sv,
    author = "Kitano, Ryuichiro and Low, Ian",
    title = "{Dark matter from baryon asymmetry}",
    eprint = "hep-ph/0411133",
    archivePrefix = "arXiv",
    doi = "10.1103/PhysRevD.71.023510",
    journal = "Phys. Rev. D",
    volume = "71",
    pages = "023510",
    year = "2005"
}

@article{Agashe:2004bm,
    author = "Agashe, Kaustubh and Servant, Geraldine",
    title = "{Baryon number in warped GUTs: Model building and (dark matter related) phenomenology}",
    eprint = "hep-ph/0411254",
    archivePrefix = "arXiv",
    reportNumber = "ANL-HEP-PR-04-18, EFI-04-06, SPHT-T04-139",
    doi = "10.1088/1475-7516/2005/02/002",
    journal = "JCAP",
    volume = "02",
    pages = "002",
    year = "2005"
}

@article{Peccei:1977hh,
    author = "Peccei, R. D. and Quinn, Helen R.",
    title = "{CP Conservation in the Presence of Instantons}",
    reportNumber = "ITP-568-STANFORD",
    doi = "10.1103/PhysRevLett.38.1440",
    journal = "Phys. Rev. Lett.",
    volume = "38",
    pages = "1440--1443",
    year = "1977"
}

@article{Cosme:2005sb,
    author = "Cosme, Nicolas and Lopez Honorez, Laura and Tytgat, Michel H. G.",
    title = "{Leptogenesis and dark matter related?}",
    eprint = "hep-ph/0506320",
    archivePrefix = "arXiv",
    reportNumber = "ULB-TH-05-14",
    doi = "10.1103/PhysRevD.72.043505",
    journal = "Phys. Rev. D",
    volume = "72",
    pages = "043505",
    year = "2005"
}

@article{Sikivie:2006ni,
    author = "Sikivie, Pierre",
    editor = "Kuster, Markus and Raffelt, Georg and Beltran, Berta",
    title = "{Axion Cosmology}",
    eprint = "astro-ph/0610440",
    archivePrefix = "arXiv",
    reportNumber = "UFIFT-HEP-06-16",
    doi = "10.1007/978-3-540-73518-2_2",
    journal = "Lect. Notes Phys.",
    volume = "741",
    pages = "19--50",
    year = "2008"
}

@article{Planck:2015fie,
    author = "Ade, P. A. R. and others",
    collaboration = "Planck",
    title = "{Planck 2015 results. XIII. Cosmological parameters}",
    eprint = "1502.01589",
    archivePrefix = "arXiv",
    primaryClass = "astro-ph.CO",
    doi = "10.1051/0004-6361/201525830",
    journal = "Astron. Astrophys.",
    volume = "594",
    pages = "A13",
    year = "2016"
}

@article{Planck:2013jfk,
    author = "Ade, P. A. R. and others",
    collaboration = "Planck",
    title = "{Planck 2013 results. XXII. Constraints on inflation}",
    eprint = "1303.5082",
    archivePrefix = "arXiv",
    primaryClass = "astro-ph.CO",
    reportNumber = "CERN-PH-TH-2013-135",
    doi = "10.1051/0004-6361/201321569",
    journal = "Astron. Astrophys.",
    volume = "571",
    pages = "A22",
    year = "2014"
}

@article{Pati:1974yy,
    author = "Pati, Jogesh C. and Salam, Abdus",
    title = "{Lepton Number as the Fourth Color}",
    reportNumber = "IC-74-7",
    doi = "10.1103/PhysRevD.10.275",
    journal = "Phys. Rev. D",
    volume = "10",
    pages = "275--289",
    year = "1974",
    note = "[Erratum: Phys.Rev.D 11, 703--703 (1975)]"
}

@article{Barrow:1991,
  title = {Baryogenesis in extended inflation. I. Baryogenesis via production and decay of supermassive bosons},
  author = {Barrow, John D. and Copeland, Edmund J. and Kolb, Edward W. and Liddle, Andrew R.},
  journal = {Phys. Rev. D},
  volume = {43},
  issue = {4},
  pages = {977--983},
  numpages = {0},
  year = {1991},
  month = {Feb},
  publisher = {American Physical Society},
  doi = {10.1103/PhysRevD.43.977},
  url = {https://link.aps.org/doi/10.1103/PhysRevD.43.977}
}

@article{Kolb_1996,
   title={Grand-Unified-Theory Baryogenesis after Preheating},
   volume={77},
   ISSN={1079-7114},
   url={http://dx.doi.org/10.1103/PhysRevLett.77.4290},
   DOI={10.1103/physrevlett.77.4290},
   number={21},
   journal={Physical Review Letters},
   publisher={American Physical Society (APS)},
   author={Kolb, Edward W. and Linde, Andrei and Riotto, Antonio},
   year={1996},
   month=Nov, pages={4290–4293} }

@article{Gu_2008,
   title={SO(10) GUT baryogenesis},
   volume={663},
   ISSN={0370-2693},
   url={http://dx.doi.org/10.1016/j.physletb.2008.04.001},
   DOI={10.1016/j.physletb.2008.04.001},
   number={1-2},
   journal={Physics Letters B},
   publisher={Elsevier BV},
   author={Gu, Pei-Hong and Sarkar, Utpal},
   year={2008},
   month=May, pages={80–82} }

@article{Hooper_2021,
   title={GUT baryogenesis with primordial black holes},
   volume={103},
   ISSN={2470-0029},
   url={http://dx.doi.org/10.1103/PhysRevD.103.043504},
   DOI={10.1103/physrevd.103.043504},
   number={4},
   journal={Physical Review D},
   publisher={American Physical Society (APS)},
   author={Hooper, Dan and Krnjaic, Gordan},
   year={2021},
   month=Feb }

@article{Erler:1991nr,
    author = "Erler, J. and Jungnickel, D. and Lauer, J.",
    title = "{Dependence of Yukawa couplings on the axionic background moduli of Z(N) orbifolds}",
    reportNumber = "SLAC-PUB-5613, MPI-PH-91-65, TUM-TH-123-91",
    doi = "10.1103/PhysRevD.45.3651",
    journal = "Phys. Rev. D",
    volume = "45",
    pages = "3651--3668",
    year = "1992"
}

@article{Dent:2001cc,
    author = "Dent, Thomas",
    title = "{CP violation and modular symmetries}",
    eprint = "hep-ph/0105285",
    archivePrefix = "arXiv",
    doi = "10.1103/PhysRevD.64.056005",
    journal = "Phys. Rev. D",
    volume = "64",
    pages = "056005",
    year = "2001"
}

@article{Kobayashi:2003gf,
    author = "Kobayashi, Tatsuo and Lebedev, Oleg",
    title = "{Heterotic string backgrounds and CP violation}",
    eprint = "hep-th/0304212",
    archivePrefix = "arXiv",
    reportNumber = "KUNS-1836",
    doi = "10.1016/S0370-2693(03)00751-2",
    journal = "Phys. Lett. B",
    volume = "565",
    pages = "193--200",
    year = "2003"
}

@article{Ishiguro:2024xph,
    author = "Ishiguro, Keiya and Kobayashi, Tatsuo and Nishimura, Satsuki and Otsuka, Hajime",
    title = "{Modular forms and hierarchical Yukawa couplings in heterotic Calabi-Yau compactifications}",
    eprint = "2402.13563",
    archivePrefix = "arXiv",
    primaryClass = "hep-th",
    reportNumber = "EPHOU-24-002, KEK-TH-2601, KYUSHU-HET-281",
    doi = "10.1007/JHEP08(2024)088",
    journal = "JHEP",
    volume = "08",
    pages = "088",
    year = "2024"
}

@article{Buchmuller:2005eh,
    author = "Buchmuller, W. and Peccei, R. D. and Yanagida, T.",
    title = "{Leptogenesis as the origin of matter}",
    eprint = "hep-ph/0502169",
    archivePrefix = "arXiv",
    reportNumber = "DESY-05-031",
    doi = "10.1146/annurev.nucl.55.090704.151558",
    journal = "Ann. Rev. Nucl. Part. Sci.",
    volume = "55",
    pages = "311--355",
    year = "2005"
}

@article{Datta:2025vyu,
    author = "Datta, Satyabrata and Ghoshal, Anish and Spalding, Angus and White, Graham",
    title = "{Gravitational wave spectral shapes as a probe of long lived right-handed neutrinos, leptogenesis and dark matter. Global versus local B {\ensuremath{-}} L cosmic strings}",
    eprint = "2511.01779",
    archivePrefix = "arXiv",
    primaryClass = "astro-ph.CO",
    doi = "10.1007/JHEP03(2026)245",
    journal = "JHEP",
    volume = "03",
    pages = "245",
    year = "2026"
}

@article{Pereira:2023xiw,
    author = "Pereira, David S. and Ferraz, Jo{\~a}o and Lobo, Francisco S. N. and Mimoso, Jos{\'e} P.",
    title = "{Baryogenesis: A Symmetry Breaking in the Primordial Universe Revisited}",
    eprint = "2312.14080",
    archivePrefix = "arXiv",
    primaryClass = "gr-qc",
    doi = "10.3390/sym16010013",
    journal = "Symmetry",
    volume = "16",
    number = "1",
    pages = "13",
    year = "2024"
}

@book{so10,
    author = "Alp Deniz Özer",
    title = "SO (10) - Grand Unification and Fermion Masses",
    publisher = "Ludwig-Maximilians-Universität München",
    year = "2005"
}
\end{document}